\documentclass[10pt,journal,cspaper]{IEEEtran}
\usepackage{amsmath,amsfonts}
\usepackage{algorithmic}
\usepackage{algorithm}
\usepackage{array}
\usepackage[caption=false,font=normalsize,labelfont=sf,textfont=sf]{subfig}
\usepackage{textcomp}
\usepackage{stfloats}
\usepackage{url}
\usepackage{verbatim}
\usepackage{graphicx}
\usepackage{cite}
\usepackage{orcidlink}
\hypersetup{hidelinks}
\usepackage{listings}
\begin{document}
\bstctlcite{IEEEexample:BSTcontrol}

\title{Mentaid App: A Runtime-Composable and
State-Aware Interface Architecture for Embedded Instruments}

\author{Thilina~S.~Ambagahawaththa\orcidlink{0000-0002-0521-6746},~
\IEEEmembership{Member,~IEEE,}
and Yasser~Khan\orcidlink{0000-0003-2290-0854},~
\IEEEmembership{Senior Member,~IEEE}%

\thanks{This work was supported by the National Institutes of Health under Grant R61MH135407.}%

\thanks{The authors are with the Ming Hsieh Department of Electrical and Computer Engineering, the Institute for Technology and Medical Systems (ITEMS), Keck School of Medicine, and the Alfred E. Mann Department of Biomedical Engineering, University of Southern California, Los Angeles, CA 90089, USA (e-mail: ambagaha@usc.edu; yasser.khan@usc.edu).}%

\thanks{Corresponding author: Yasser Khan.}%

}

\maketitle

\begin{abstract}
Embedded instruments usually ship with an application-specific interface that must be rewritten whenever the instrument changes. This letter presents Mentaid App, a runtime-composable and state-aware interface architecture. The instrument declares its measurement streams and control operations in a capability schema. The user composes a dashboard from reusable widget containers bound to that schema, while message dispatch and notification handling stay centralized, so the application is never recompiled. Device capabilities, presentation configuration, and operational state are kept separate and linked by a common messaging contract. The dashboard configuration is stored locally and rebuilt only after validation against the connected device and its schema, whereas operational state is always read back from the device and no command is replayed. An Android reference implementation composed dashboards, controlled acquisition, and restored dashboards on the Zephyr-based Mentaid OS and on independently written Arduino firmware. Application-level validation passed 297 automated checks, including 195 functional tests.
\end{abstract}


\section{Introduction}
\IEEEPARstart{E}{mbedded} instruments, such as wearable health monitors \cite{khan2016monitoring,hassan2026optodermal}, need a user interface for data visualization, parameter configuration, and operational control. An interface written for one instrument must be revised whenever that instrument's capabilities change, which adds development and maintenance effort. Configurable instrumentation interfaces and dynamic interface generation reduce this effort by moving the device-specific part out of the application and into a reusable framework \cite{jenkins2018abeview,staacks2025phyphox,gupta2024oneiot}.

Device-independent interface generation was demonstrated by the Personal Universal Controller (PUC) \cite{nichols2009puc} and continues in standardized capability descriptions \cite{w3c2023thingdescription} and ontology-based interface specifications \cite{dacosta2026ontologyui}. Model-driven methods generate and customize such interfaces \cite{brambilla2017iotui,bezerra2019reactiveui}, and IoT mashups and semantic dashboarding let users compose interfaces from connected resources \cite{blackstock2012wotkit,vandenhautte2020dashboard}.

Table~\ref{tab:related_work} compares representative systems by how an interface is composed and how a composed interface is recovered. ABE-VIEW and phyphox configure the interface from device-issued instructions or experiment definitions. OneIoT and the PUC generate it from capability descriptions. WoTKit and semantic dashboarding add user-composed dashboards, which are stored on a server or managed by a broker. Autonomous embedded instruments add a requirement: they keep operating while the link is down or the application is closed, so on reconnection the application should rebuild the user's dashboard from local storage without altering ongoing instrument operation.

This letter presents Mentaid App, a runtime-composable and state-aware interface architecture. It contributes: 1) dashboards that users compose from reusable widget containers bound to schema-defined streams and operations; 2) centralized message dispatch and notification handling, which keep protocol logic out of the widgets; 3) local presentation configurations that are restored only after schema validation, with operational state always taken from the device; and 4) a common messaging contract, demonstrated with two independent firmware implementations.

\begin{table}[!t]
\caption{Architectural Comparison with Related Work}
\label{tab:related_work}
\centering
\footnotesize
\setlength{\tabcolsep}{3pt}
\renewcommand{\arraystretch}{1.25}
\begin{tabular}{@{}
    >{\raggedright\arraybackslash}p{0.23\columnwidth}
    >{\raggedright\arraybackslash}p{0.34\columnwidth}
    >{\raggedright\arraybackslash}p{0.36\columnwidth}
@{}}
\hline
\textbf{Approach} &
\textbf{Interface composition} &
\textbf{Presentation recovery} \\
\hline
ABE-VIEW \cite{jenkins2018abeview} &
Device-issued instructions &
NR \\

phyphox \cite{staacks2025phyphox} &
XML experiment definitions &
Reusable experiment definitions \\

OneIoT \cite{gupta2024oneiot} &
Manifest-based generation &
NR \\

PUC \cite{nichols2009puc} &
Appliance descriptions &
NR \\

WoTKit \cite{blackstock2012wotkit} &
User-composed widgets &
Server-stored dashboards \\

Semantic dashboarding \cite{vandenhautte2020dashboard} &
Semantic widget composition &
Broker-managed persistence \\
\hline
\textbf{Mentaid App} &
User-composed, schema-bound containers &
Local schema-validated restoration and state reconciliation \\
\hline
\multicolumn{3}{@{}l@{}}{\scriptsize NR: presentation recovery not reported in the cited work.}
\end{tabular}
\end{table}

\section{Proposed Architecture}

\subsection{Architectural Overview}
\begin{figure*}[!t]
\centering
\includegraphics[width=\textwidth]{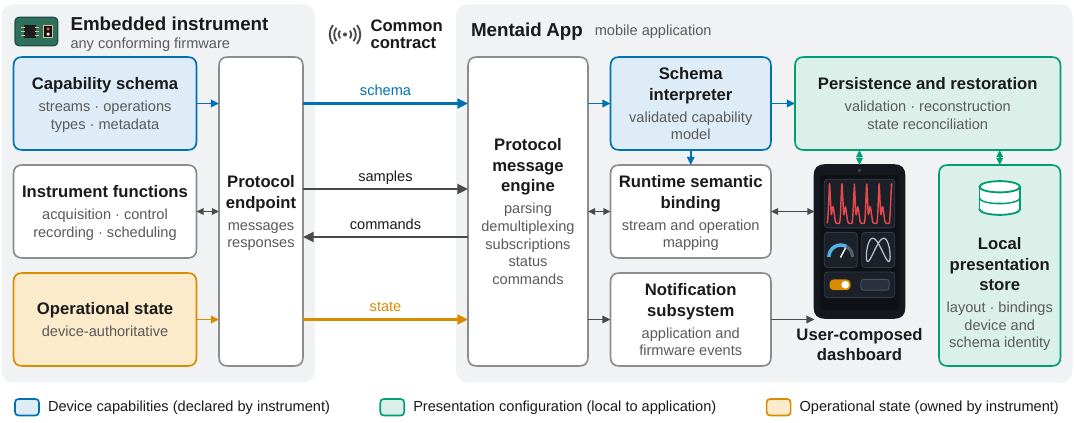}
\caption{Mentaid App architecture. The common contract (schema semantics, message protocol, and transport layer) carries the schema, samples, commands, and state. Transport of firmware-originated events is an architectural extension.}
\label{fig:architecture}
\end{figure*}

The architecture (Fig.~\ref{fig:architecture}) separates three independently managed domains. The instrument declares its capabilities in a machine-readable schema and remains the sole authority over operational state, such as whether acquisition is running. The presentation configuration, i.e., the dashboard widgets and their bindings, is created by the user and kept locally by the application. A common messaging contract connects the two sides, so the application needs no firmware-specific interface logic.

\subsection{Schema and Messaging Contract}
The capability schema declares each measurement stream and control operation through an identifier, a data type, and associated metadata. It lists the resources available for runtime composition and does not prescribe a layout. The schema interpreter builds a validated capability model from it, which is later used for both semantic binding and dashboard restoration.

The messaging contract covers schema exchange, measurement delivery, stream subscriptions, control commands, and operational-state responses. A single protocol message engine parses and demultiplexes all incoming messages, independently of any widget instance. Widgets therefore reach instrument resources through semantic identifiers and never call firmware-specific communication routines.

\subsection{Runtime Composition and Notification Handling}
The application does not generate a complete device-specific interface. Instead, the user assembles a dashboard from reusable widget containers. Each container holds its own presentation configuration, its semantic bindings, and the visualization or interaction primitives it displays, so the dashboard can be reorganized without any change to the instrument.

Five container types are supported: waveform plots, \mbox{X--Y} plots, numerical displays, gauges, and composite Control+View panels. A Control+View panel groups related measurements and controls without a fixed layout, can be viewer-only, control-only, or combined, and nests the primitives listed in Table~\ref{tab:widget_configuration}. An \mbox{X--Y} plot pairs two samples only when their device timestamps are identical.

A container is bound to schema-defined streams or control operations through their semantic identifiers. Several containers can show the same stream with different presentation parameters, such as visualization type, time window, and display mode. The presentation configuration is kept apart from the transient measurement buffers and from device-reported operational state, so a container can be rebuilt later without restoring obsolete runtime values.

Control primitives are of two kinds. A persistent control, such as a toggle, mirrors a device state and is reconciled with the value the device reports. A momentary action, such as an event marker, invokes a schema-defined operation and has no state to represent. A new instrument-specific action therefore needs only an entry in the capability description, not a dedicated interface component.

\begin{table}[!t]
\caption{Dashboard Containers and Supported Configurations}
\label{tab:widget_configuration}
\centering
\footnotesize
\setlength{\tabcolsep}{3pt}
\renewcommand{\arraystretch}{1.25}
\begin{tabular}{@{}
    >{\raggedright\arraybackslash}p{0.23\columnwidth}
    >{\raggedright\arraybackslash}p{0.24\columnwidth}
    >{\raggedright\arraybackslash}p{0.46\columnwidth}
@{}}
\hline
\textbf{Container} &
\textbf{Binding} &
\textbf{Configuration / primitives} \\
\hline
Plot &
Single stream &
Time/point window, scroll/sweep mode \\

X--Y Plot &
Two streams of equal declared rate &
Axis bindings, plot style, history length \\

Number &
Single stream &
Latest value, rolling statistics \\

Gauge &
Single stream &
Display range, exponential smoothing, threshold markers \\

Control+View &
Streams and operations &
Grouped plots, numbers, gauges, status/info, numeric adjustment, toggles, choices, momentary actions \\
\hline
\end{tabular}
\end{table}

Message routing follows the decoupling of communicating components found in publish/subscribe systems \cite{eugster2003pubsub}. A central dispatcher delivers measurement data and operational-state responses to the runtime bindings that subscribed to them. A generalized notification subsystem handles application-generated events and provides an extension point for firmware-originated notifications. Neither protocol reception nor notification handling is embedded in a widget, which keeps the presentation components independent of device-specific communication mechanisms.

\subsection{Persistence and State Reconciliation}
In line with the local-first principle of local data availability \cite{kleppmann2019localfirst}, the application saves each applied presentation configuration as a local checkpoint. The checkpoint holds the widget parameters, the semantic bindings, and the device and schema identifiers, but neither measurements nor operational state.

\begin{figure}[!t]
\centering
\includegraphics[width=\columnwidth]{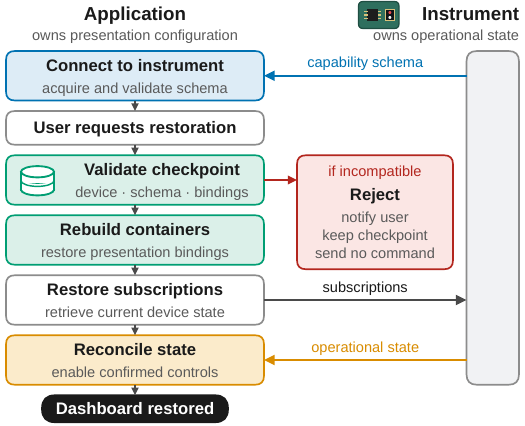}
\caption{Schema-validated dashboard restoration and device-authoritative state reconciliation. No earlier command is replayed.}
\label{fig:restoration}
\end{figure}

Fig.~\ref{fig:restoration} shows the restoration sequence. When the user requests restoration, the checkpoint is validated against the connected device and its current schema. An incompatible checkpoint is rejected: the user is notified, the checkpoint is left unchanged, and no operational command is issued. Otherwise, the containers are rebuilt, the required stream subscriptions are re-established, and the current operational state is retrieved from the instrument. Persistent controls are enabled only after they are synchronized with this freshly reported state. Momentary actions and earlier operational commands are never replayed.

\section{Reference Implementations}
\label{sec:implementation}
The reference implementation, Mentaid App v1.1.0, runs on Android and is written in HTML, CSS, and JavaScript within the Apache Cordova framework. Bluetooth Low Energy (BLE) provides the transport, while schema interpretation, runtime composition, notification handling, and presentation restoration operate at the application layer. The message engine and schema interpreter are implemented in \texttt{ble.js}; the dashboard, semantic binding, and restoration in \texttt{dashboard.html}, \texttt{dashboard.js}, and \texttt{configure.js}; and notifications in \texttt{notifications.js}.

\begin{figure*}[!t]
\centering
\includegraphics[width=\textwidth]{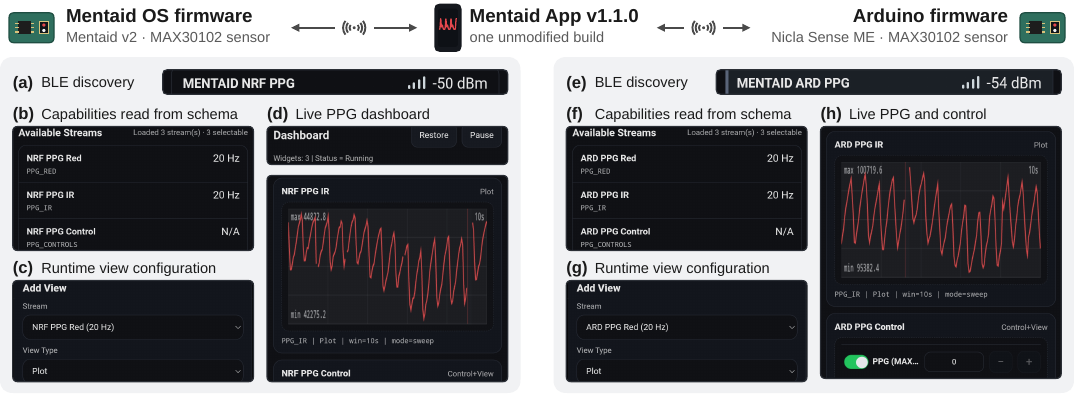}
\caption{Demonstration with one unmodified Mentaid App build: (a)--(d) Mentaid OS firmware and (e)--(h) independently written Arduino firmware. Panels are crops of application screenshots; the header row is schematic.}
\label{fig:experiments}
\end{figure*}

Two embedded implementations were developed: a declaratively configured Mentaid v2 platform \cite{ambagahawaththa2026mentaidv2} running the Zephyr-based Mentaid OS \cite{ambagahawaththa2026mentaidos}, and an Arduino Nicla Sense ME with independently written firmware. Both acquire red and infrared photoplethysmography (PPG) signals \cite{khan2018oximeter} from a MAX30102 sensor at a configured rate of 200~Hz, expose two 20~Hz measurement streams, and support acquisition control through the common messaging contract.

Listing~\ref{lst:schema} is an excerpt of the capability description used by the Mentaid OS implementation. The Arduino description changes only the three display names and is compiled into the compact wire representation by the same schema-generation tool. The stream identifiers and the control operation are identical on both platforms, whereas the acquisition and execution mechanisms behind them are implemented independently.

At build time, the human-readable JSONC description is translated into Compact Device Schema v2, which uses positional records, numeric enumerations, bit masks, and a deduplicated string table. The schema length and a CRC32 value serve as a fingerprint for the compatibility check during restoration. Binary sample messages identify a stream by its index in schema order instead of repeating its human-readable identifier, and the semantic bindings keep the original identifiers at the application layer. Legacy textual sample decoding is also supported.

\begingroup
\makeatletter
\let\mentaidoldcaption\lst@makecaption
\renewcommand{\lst@makecaption}[2]{%
  \mentaidoldcaption{#1}{#2}%
  \par\vskip 8pt\relax
}
\makeatother

\begin{lstlisting}[
    caption={Representative excerpt of the capability schema.},
    label={lst:schema},
    basicstyle=\scriptsize\ttfamily,
    frame=single,
    framerule=0.4pt,
    framesep=5pt,
    columns=fullflexible,
    keepspaces=true,
    showstringspaces=false,
    breaklines=true,
    captionpos=t,
    aboveskip=6pt,
    belowskip=6pt,
    xleftmargin=5pt,
    xrightmargin=5pt
]
[
  { "id": "PPG_RED", "name": "NRF PPG Red",
    "rate": "20 Hz" },
  { "id": "PPG_IR", "name": "NRF PPG IR",
    "rate": "20 Hz" },
  { "id": "PPG_CONTROLS",
    "meta": {
      "kind": "controlview",
      "controlview": {
        "controls": [{
          "control_type": "toggle_only",
          "ctl": {"op": "SET_PPG", "ack": true}
        }]
      }
    }
  }
]
\end{lstlisting}
\endgroup

\section{Experimental Evaluation}
Firmware interoperability and runtime composability were evaluated with MAX30102 PPG acquisition on both platforms, configured as in Section~\ref{sec:implementation}. Each device described its two measurement streams and one acquisition control in Compact Device Schema v2, with a wire representation of 199~bytes per device.

Fig.~\ref{fig:experiments} follows the same sequence on each platform: device discovery, display of the schema-derived capabilities, runtime configuration of a plot, and live PPG visualization. The same unmodified application built a dashboard for each device and controlled acquisition through the common messaging contract, as in Fig.~\ref{fig:experiments}(h). Although the two firmware implementations are independent, the application used the same schema interpretation, widget rendering, semantic binding, and control handling for both. Neither the Mentaid OS core nor the application had to be modified.

Dashboard restoration was verified after closing the application and reconnecting to the device. The previously configured widgets were rebuilt without manual reconfiguration, and the acquisition control was synchronized with the operational state reported by the device. The persisted presentation configuration is thus independent of instrument execution.

In addition, application-level validation passed 297 source-level checks, including 195 functional tests of configuration, stream handling, restoration, control-state reconciliation, and visualization logic. These checks do not constitute exhaustive hardware validation.

\section{Conclusion}
Mentaid App combines reusable widget containers, runtime semantic binding, generalized notification handling, and schema-validated presentation restoration in one interface architecture for embedded instruments. Because presentation configuration is separated from device-authoritative operational state, a dashboard can be rebuilt without replaying earlier operational commands. Demonstrations with the Zephyr-based Mentaid OS and with independently implemented Arduino firmware show that runtime-composable instrumentation interfaces are feasible without modifying the application. These results support the reuse of one presentation architecture across conforming embedded firmware implementations.

\section*{Acknowledgments}
ChatGPT (OpenAI) assisted with software development and verification, with drafting of the experimental firmware code, and with drafting and revising the text. Claude (Anthropic) assisted with language editing of the text.

\bibliographystyle{IEEEtran}
\bibliography{references}

@article{nichols2009puc,
  author = {Nichols, Jeffrey and Myers, Brad A.},
  title = {Creating a Lightweight User Interface Description Language: An Overview and Analysis of the Personal Universal Controller Project},
  journal = {ACM Trans. Comput.-Hum. Interact.},
  year = {2009},
  volume = {16},
  number = {4},
  pages = {17:1--17:37},
  month = nov,
  doi = {10.1145/1614390.1614392}
}

@article{jenkins2018abeview,
  author = {Jenkins, Daniel M. and Kurasaki, Ryan},
  title = {{ABE-VIEW}: Android Interface for Wireless Data Acquisition and Control},
  journal = {Sensors},
  year = {2018},
  volume = {18},
  number = {8},
  pages = {2647},
  month = aug,
  doi = {10.3390/s18082647}
}

@article{staacks2025phyphox,
  author = {Staacks, Sebastian and Dorsel, Dominik and Krampe, Alexander and Hagedorn, Marcel and Leier, Edward and Heinke, Heidrun and Stampfer, Christoph},
  title = {Bluetooth Sensors in {phyphox} with Arduino and {MicroPython}: Paving the Way from an Idea to an Experiment for Teachers and Learners},
  journal = {Phys. Educ.},
  year = {2025},
  volume = {60},
  number = {3},
  pages = {035014},
  doi = {10.1088/1361-6552/adbf5f}
}

@article{gupta2024oneiot,
  author = {Gupta, Nayancy and Banda, Gourinath and Bommakanti, Krishna Chaitanya and Kothapalli, Venkata Srinivas},
  title = {A Novel {IoT}-Device Management Platform for On-the-Fly Generation of User Interface via Manifest-File Addressing Heterogeneity},
  journal = {PeerJ Comput. Sci.},
  year = {2024},
  volume = {10},
  pages = {e2480},
  month = nov,
  doi = {10.7717/peerj-cs.2480}
}

@misc{w3c2023thingdescription,
  author = {{World Wide Web Consortium}},
  title = {Web of Things ({WoT}) Thing Description 1.1},
  year = {2023},
  month = dec,
  howpublished = {W3C Recommendation},
  url = {https://www.w3.org/TR/2023/REC-wot-thing-description11-20231205/}
}

@inproceedings{bezerra2019reactiveui,
  author = {Bezerra, Jagni Dasa Horta and de Souza, Cidcley Teixeira},
  title = {A Model-Based Approach to Generate Reactive and Customizable User Interfaces for the Web of Things},
  booktitle = {Proc. 25th Brazilian Symp. Multimedia and the Web (WebMedia)},
  year = {2019},
  pages = {57--60},
  doi = {10.1145/3323503.3360631}
}

@article{vandenhautte2020dashboard,
  author = {Vanden Hautte, Sander and Moens, Pieter and Van Herwegen, Joachim and De Paepe, Dieter and Steenwinckel, Bram and Verstichel, Stijn and Ongenae, Femke and Van Hoecke, Sofie},
  title = {A Dynamic Dashboarding Application for Fleet Monitoring Using Semantic Web of Things Technologies},
  journal = {Sensors},
  year = {2020},
  volume = {20},
  number = {4},
  pages = {1152},
  month = feb,
  doi = {10.3390/s20041152}
}

@inproceedings{blackstock2012wotkit,
  author = {Blackstock, Michael and Lea, Rodger},
  title = {{IoT} Mashups with the {WoTKit}},
  booktitle = {Proc. 3rd Int. Conf. Internet of Things (IoT)},
  year = {2012},
  pages = {159--166},
  doi = {10.1109/IOT.2012.6402318}
}

@article{brambilla2017iotui,
  author = {Brambilla, Marco and Umuhoza, Eric and Acerbis, Roberto},
  title = {Model-Driven Development of User Interfaces for {IoT} Systems via Domain-Specific Components and Patterns},
  journal = {J. Internet Serv. Appl.},
  year = {2017},
  volume = {8},
  number = {1},
  pages = {14},
  month = sep,
  doi = {10.1186/s13174-017-0064-1}
}

@inproceedings{dacosta2026ontologyui,
  author = {da Costa, Daniel Theisges and Costa, J{\'u}lio and Matos, Paulo Jorge Teixeira and Corti, Ramon Gallinad and Vilanova Arbos, Ramon and Pereira, Maria Jo{\~a}o Varanda},
  title = {An {OWL/RDF} Ontology for Declarative User Interface Generation},
  booktitle = {Proc. 15th Symp. Languages, Applications and Technologies (SLATE)},
  series = {OASIcs},
  volume = {144},
  year = {2026},
  pages = {14:1--14:11},
  doi = {10.4230/OASIcs.SLATE.2026.14}
}

@article{eugster2003pubsub,
  author = {Eugster, Patrick Th. and Felber, Pascal A. and Guerraoui, Rachid and Kermarrec, Anne-Marie},
  title = {The Many Faces of Publish/Subscribe},
  journal = {ACM Comput. Surv.},
  year = {2003},
  volume = {35},
  number = {2},
  pages = {114--131},
  month = jun,
  doi = {10.1145/857076.857078}
}

@inproceedings{kleppmann2019localfirst,
  author = {Kleppmann, Martin and Wiggins, Adam and van Hardenberg, Peter and McGranaghan, Mark},
  title = {Local-First Software: You Own Your Data, in Spite of the Cloud},
  booktitle = {Proc. ACM SIGPLAN Int. Symp. New Ideas, Paradigms, and Reflections on Programming and Software (Onward!)},
  year = {2019},
  pages = {154--178},
  doi = {10.1145/3359591.3359737}
}

@article{ambagahawaththa2026mentaidos,
  author  = {Ambagahawaththa, Thilina S. and Khan, Yasser},
  title   = {{Mentaid OS}: A Declarative Architecture for Wearable Embedded Systems},
  journal = {arXiv preprint arXiv:2612.14534},
  year    = {2026},
  month   = dec,
  doi = {10.48550/arXiv.2612.14534},
  url     = {https://arxiv.org/abs/2612.14534}
}

@article{ambagahawaththa2026mentaidv2,
    author  = {Ambagahawaththa, Thilina S. and Ferdoushi, Munia and Khan, Yasser},
    title   = {A modular wearable platform for simultaneous biochemical, biophotonic, and bioelectronic sensing},
    journal = {bioRxiv},
    year    = {2026},
    month   = dec,
    note    = {Preprint},
    doi     = {10.64898/2026.12.08.772381},
    url     = {https://doi.org/10.64898/2026.12.08.772381}
}

@article{khan2016monitoring,
  author = {Khan, Yasser and Ostfeld, Aminy E. and Lochner, Claire M. and Pierre, Adrien and Arias, Ana C.},
  title = {Monitoring of Vital Signs with Flexible and Wearable Medical Devices},
  journal = {Adv. Mater.},
  year = {2016},
  volume = {28},
  number = {22},
  pages = {4373--4395},
  month = jun,
  doi = {10.1002/adma.201504366}
}

@article{khan2018oximeter,
  author = {Khan, Yasser and Han, Donggeon and Pierre, Adrien and Ting, Jonathan and Wang, Xingchun and Lochner, Claire M. and Bovo, Gianluca and Yaacobi-Gross, Nir and Newsome, Chris and Wilson, Richard and Arias, Ana C.},
  title = {A Flexible Organic Reflectance Oximeter Array},
  journal = {Proc. Nat. Acad. Sci. USA},
  year = {2018},
  volume = {115},
  number = {47},
  pages = {E11{}015--E11{}024},
  month = nov,
  doi = {10.1073/pnas.1813053115}
}

@article{hassan2026optodermal,
  author = {Hassan, Md Farhad and Das, Shounak and Addepalli, Dolendra Vikas and Xiong, Leikhang and Islam, Mohammad Shafiqul and Rakib, A. K. M. and Tasnim, Samiha and Yu, Xiao and Rawson, Emily and Arfan, Mohammed and Brun, Antonin and Lucas, Gale M. and Becerik-Gerber, Bur{\c{c}}in and Frank, Adam and Khan, Yasser},
  title = {All-Optical Sensing of Dermal Activity Enables an {AI}-Powered Wearable Ring for Continuous Stress Monitoring},
  journal = {Sci. Adv.},
  year = {2026},
  volume = {12},
  number = {46},
  pages = {eaeh0459},
  month = nov,
  doi = {10.1126/sciadv.aeh0459}
}

@IEEEtranBSTCTL{IEEEexample:BSTcontrol,
  CTLuse_forced_etal       = "yes",
  CTLmax_names_forced_etal = "6",
  CTLnames_show_etal       = "1"
}

\end{document}